\RequirePackage{fix-cm}
\documentclass[twocolumn,epjc3]{svjour3}  
\smartqed  
\RequirePackage{graphicx}
\usepackage{siunitx}
\DeclareSIUnit{\squaredegree}{\degree\squared}
\DeclareSIUnit{\degrees}{degrees}
\DeclareSIUnit{\year}{yr}
\usepackage{float}
\usepackage{multirow}
\usepackage{multicol}
\usepackage{booktabs}
\usepackage{dblfloatfix}
\usepackage{array}
\newcolumntype{L}[1]{>{\raggedright\arraybackslash}p{#1}}
\newcolumntype{P}[1]{>{\raggedright\arraybackslash}p{#1}}
\RequirePackage[colorlinks,citecolor=blue,urlcolor=blue,linkcolor=blue]{hyperref}
\journalname{Eur. Phys. J. C}
\begin{document}

\title{Quantifying the Impact of Birefringence on Radio-Based In-Ice Neutrino Detectors}


\author{Nils Heyer\thanksref{e1,addr1}
        \and
        Christian Glaser\thanksref{addr1, addr2,addr3} 
}

\thankstext{e1}{e-mail: nils.heyer@physics.uu.se}


\institute{Dept. of Physics and Astronomy, Uppsala University, Box 516, SE-75120 Uppsala, Sweden \label{addr1}
           \and
           Dept. of Physics, TU Dortmund University, Dortmund, Germany\label{addr2}
           \and
           {LAMARR} Institute for Machine Learning and Artificial Intelligence, Dortmund, Germany \label{addr3}
           }
           
\date{Received: date / Accepted: date}

\maketitle

\begin{abstract}
Polar ice is the detector medium of choice for several current and future radio-based neutrino detectors. To understand and interpret the signals measured by their antennas, the glacial ice through which the radio waves propagate for several kilometers must be modeled with sufficient precision. Due to gravitational pressure and glacial ice flow, South Polar ice is an anisotropic medium, i.e., the refractive index has a small directional dependency. This alters radio signals traversing it by changing their polarization and introducing a time shift. For the first time, we quantify the impact on the ability to reconstruct the neutrino's energy and direction. We find that these birefringence effects can be learned by a deep-learning model used to reconstruct neutrino properties, achieving energy and direction resolution similar to or better than that of previous studies that ignored birefringence. Furthermore, the sensitivity of radio detectors is impacted by birefringence in a small but non-negligible way, by reducing the amount of detectable neutrino interactions by up to 10\% when the trigger is based on a vertically polarized antenna but increasing the detection rate by up to 10\% when the trigger is based on a horizontally polarized antenna.
\end{abstract}


\section{Introduction}\label{sec:intro}

The detection of cosmic neutrinos has opened a new window into our universe \cite{high_energy_neutrinos}, completing the multi-messenger connection with cosmic rays \cite{cosmic_rays}, gamma rays \cite{gamma_rays}, and gravitational waves \cite{gravitational_waves}. The IceCube Neutrino Observatory located at the South Pole was the first experiment to measure the cosmic neutrino flux \cite{cosmic_neutrino_flux} and find evidence for several sources of cosmic neutrinos \cite{icecube_TX,icecube_NGC}, including our own galaxy \cite{icecube_galaxy}. In recent years, the KM3NET detector located in the Mediterranean Sea has measured the most energetic neutrino to date at \SI{\sim220}{\peta \eV} \cite{km3net}. Several experimental efforts are underway to extend the energy reach of neutrino telescopes to ultra-high energies (UHE) in the \si{EeV} range. 

To cope with the rapidly decreasing flux of cosmic neutrinos in the UHE range, new detectors have to be orders of magnitude larger than IceCube or KM3NET. Radio detectors embedded in Polar ice are one of the promising approaches to measure the UHE neutrino flux \cite{Barwick_book}. Here, radio antennas are sensitive to small radio flashes produced by neutrino-induced particle cascades in the glacier. The radio emission produced in this way is called Askaryan radiation \cite{Askaryan1961,Askaryan1965}. The long attenuation length of radio waves in ice \cite{barwick2005south} and the cost-effective instrumentation method of antennas deployed close to the ice surface make it feasible to build a detector that can monitor several hundred cubic kilometers of ice. The Radio Neutrino Observatory in Greenland (RNO-G) \cite{Aguilar_2021}, currently under construction, and the IceCube-Gen2 Radio array \cite{Gen2WhitePaper}, planned for deployment near the South Pole, both follow this strategy of using the largest glaciers on Earth as their detector medium.

As a natural medium, glacial ice introduces several difficulties when trying to understand the radio signals from neutrino interactions that these experiments hope to measure. The refractive index itself changes due to the gradual snow accumulation from loosely packed snow at the surface to firn in the top \SI{\sim 200}{\meter}, and finally to solid ice below the firn layer \cite{Herron1980FirnDA}. This density gradient leads to a gradual change in the refractive index from around 1.3 at the surface to 1.78 for solid ice \cite{tc-18-3433-2024,RNOG2026NofZMeasurement}. This results in a downward bending of the ray paths that radio signals propagate on, generally resulting in two trajectories from a single source capable of reaching an antenna near the surface. Furthermore, layers in the ice can result in horizontal ray trajectories \cite{PhysRevD.98.043010,Barwick:2018rsp}, and reflections of cosmic ray signals capable of mimicking a neutrino signal from below \cite{COLEMAN2025103136}. In addition, there are many impurities in the ice, such as air bubbles, ash or dust layers, as well as other chemical sediments. Here, we are concerned with birefringence, caused by different ice crystal orientations due to mechanical pressure.

Birefringence is a property describing a material where the refractive index depends on the polarization and the propagation direction of the pulse traversing it \cite{Born_Wolf}. In this way, it is also expected to affect neutrino-induced radio signals \cite{Jordan,Amy,Heyer2023}. For a complex structure such as glacial ice, several aspects contribute to its anisotropic properties. As a hexagonal crystal, conventional ice ($I_h$) naturally has birefringent properties due to the anisotropic orientation of molecules and the related charge distribution \cite{Hargreaves_1978}. This property has a macroscopic effect when most crystals in a given volume align, which, for a large glacier, is caused by mechanical stress. First, the vertical pressure on the ice sheet from accumulating snow separates the permittivity along the vertical axis from that along the horizontal axes. Second, natural glacier flow pushes ice crystals into a preferred direction, breaking azimuthal symmetry. In this way, glacial ice is biaxial birefringent, where all three entries in the dielectric tensor differ from each other \cite{Jordan,voigt}. The ice flow at South Pole is \SI{\sim10}{\meter\per\year} \cite{ice_flow_sp}, pointing in \SI{41\pm2}{\degree} with respect to Grid North \cite{Jordan}. In an IceCube study investigating birefringence, \SI{40\pm1}{\degree} was found for the ice flow direction \cite{tc-18-75-2024}. 

For the IceCube Neutrino Observatory, operating continuously for over a decade at the South Pole, anisotropic ice properties have been a major source of uncertainty \cite{Chirkin:2013lpu}. Here, the way optical light propagates to the photomultiplier tubes used to capture the Cherenkov radiation that IceCube is sensitive to is impacted by the anisotropy in the ice. However, in recent years, dedicated studies have improved the understanding of the properties of birefringent ice \cite{tc-18-75-2024} and, in turn, significantly enhanced the reconstruction capabilities of the detector \cite{Abbasi_2024}. Furthermore, this revised understanding directly contributed to an improved analysis of previously taken data \cite{icecube_galaxy_new,icecube_newice}. To do this, IceCube relied on extensive calibration data from dedicated light-flashers installed directly in the ice on each digital optical module, enabling accurate mapping of the full detector volume. However, the results from IceCube are not transferable to a radio detector because of the vastly different frequencies of optical light and radio waves in the $\mathcal{O}(\SI{100}{MHz})$ range. 

Because radio detectors are installed only down to \SI{\sim 150}{\meter}, no similar method exists to measure and calibrate long-propagation effects like birefringence in the same way as IceCube did. Instead, glaciological measurements of ice crystal orientation from the South Pole Ice Core (SPICEcore) borehole \cite{voigt} were used to construct a depth-dependent model of birefringence at radio frequencies, expressed as the full three-dimensional dielectric tensor as a function of depth \cite{Jordan}. In earlier work \cite{Heyer2023}, we calculated the effect of birefringence on radio propagation from first principles, with the dielectric tensor profile as the sole free parameter. The resulting simulation framework, available open-source through NuRadioMC \cite{NuRadioMC}, allowed us, for the first time, to propagate complete RF waveforms while accounting for interference arising from changes in the polarization eigenvectors along the ray path. A comparison with in-situ calibration data from the ARA and ARIANNA experiments showed good agreement for the available time-delay measurements \cite{Heyer2023}.

Despite this progress, the consequences of birefringence for the measurement and reconstruction of UHE neutrinos remain unquantified. The prevailing assessment so far has been that the time delay between polarization eigenstates encodes the distance to the neutrino interaction vertex, which should improve the neutrino energy reconstruction. At the same time, however, the rotation of signal polarization along the propagation path complicates the reconstruction of the neutrino arrival direction, introducing competing effects whose relative importance remained unclear. In this work, we resolve this open question and, for the first time, quantify whether birefringence constitutes a net benefit or a net detriment to neutrino detection and reconstruction. Furthermore, no study has investigated the sensitivity of radio neutrino detectors when taking the newly derived birefringence model into account.

\begin{figure}
  \centering
  \includegraphics[height=2.9in]{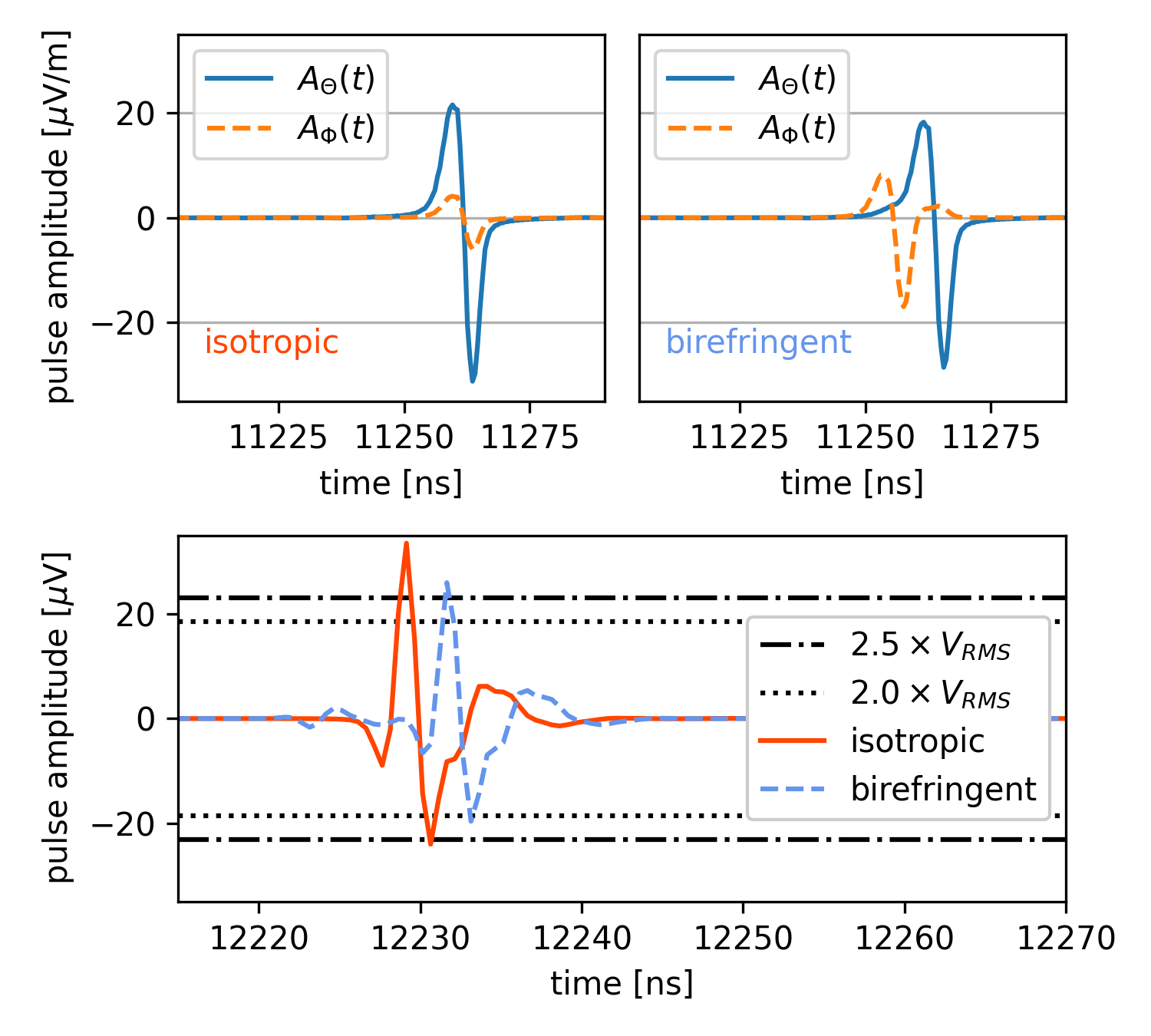}
  \caption{An example of a neutrino event measured by a Vpol antenna. In the isotropic medium, the signal reaches the $2.5 \times V_{rms}$ high-low trigger threshold, while in the birefringent medium it only reaches the $2.0 \times V_{rms}$ high-low trigger threshold. The plots in the top show the electric field arriving at the antenna in the two media (left - isotropic, right - birefringent), while the bottom plot shows the measured voltage after folding in the antenna response. Various trigger thresholds are indicated with dotted/dashed horizontal lines.}
  \label{fig:example_vpol}
\end{figure}

A challenge is the computational cost of simulating birefringence. Because the effect on a radio pulse accumulates continuously along the propagation path, accurate predictions of the signal waveform at the detector require stepping through the full ray trajectory at an infinitesimal step size, making the simulation expensive. Traditional reconstruction methods, however, demand either a fast analytical model that can be directly fitted to data, or a simple approximation capturing only high-level observables such as signal amplitude, arrival time, and polarization. The complexity of birefringence makes neither approach feasible. In this work, we solve this by using a previously developed deep neural network to determine the neutrino direction, energy, and flavor from in-ice radio detector data \cite{Heyer2026}. A large neural network can easily learn the complex correlated dependencies from the training data, which we exploit here. Here, the birefringence effects are encoded in the simulated dataset the model is trained on.

In this paper, we first discuss the general implications birefringence has on radio signals on a small scale and radio neutrino detectors on a large scale (Sec. \ref{sec:impact}). In Sec. \ref{sec:simulations} we lay out the simulation strategies used to study birefringence systematically, including the approximations necessary to make them feasible. After that, we present the results for the impact of birefringence on the sensitivity (Sec. \ref{sec:sensitivity}) and reconstruction capabilities (Sec. \ref{sec:resolution}) of in-ice radio-based neutrino detectors, including considerations concerning systematic uncertainties. Finally, we draw a conclusion from the results and give an outlook on the implications this work has for future studies of such experiments (Sec. \ref{sec:conclusion}).

\section{Birefringence Impacting Radio Neutrino Detection}\label{sec:impact}

The process by which birefringence alters a propagating radio pulse in South Polar ice has been calculated and discussed in detail in \cite{Heyer2023}. Two orthogonal polarization eigenstates of the radio pulse experience slightly different effective refractive indices, depending on their propagation direction and the dielectric tensor at a specific depth. Therefore, both pulses accumulate small incremental time delays while interfering with each other. When propagating over several kilometers, as neutrino-induced signals often do, this causes macroscopic changes that impact the detection of the pulses. These macroscopic changes have a strong dependence on the direction in which the pulses propagate with respect to the ice flow. For geometries where the radio signals propagate in a direction perpendicular to the ice flow, larger time delays between the eigenstates can be observed. For geometries where the radio signals propagate in a direction parallel to the ice flow, smaller time delays between the eigenstates can be observed. Changes in the pulse shape are more complex, as the interference from changes in the polarization vectors (largest at angles other than parallel or perpendicular to the ice flow) interplays with the accumulated time delay (largest at angles perpendicular to the ice flow) to create the final pulse shape. 

\begin{figure}
  \centering
  \includegraphics[height=2.9in]{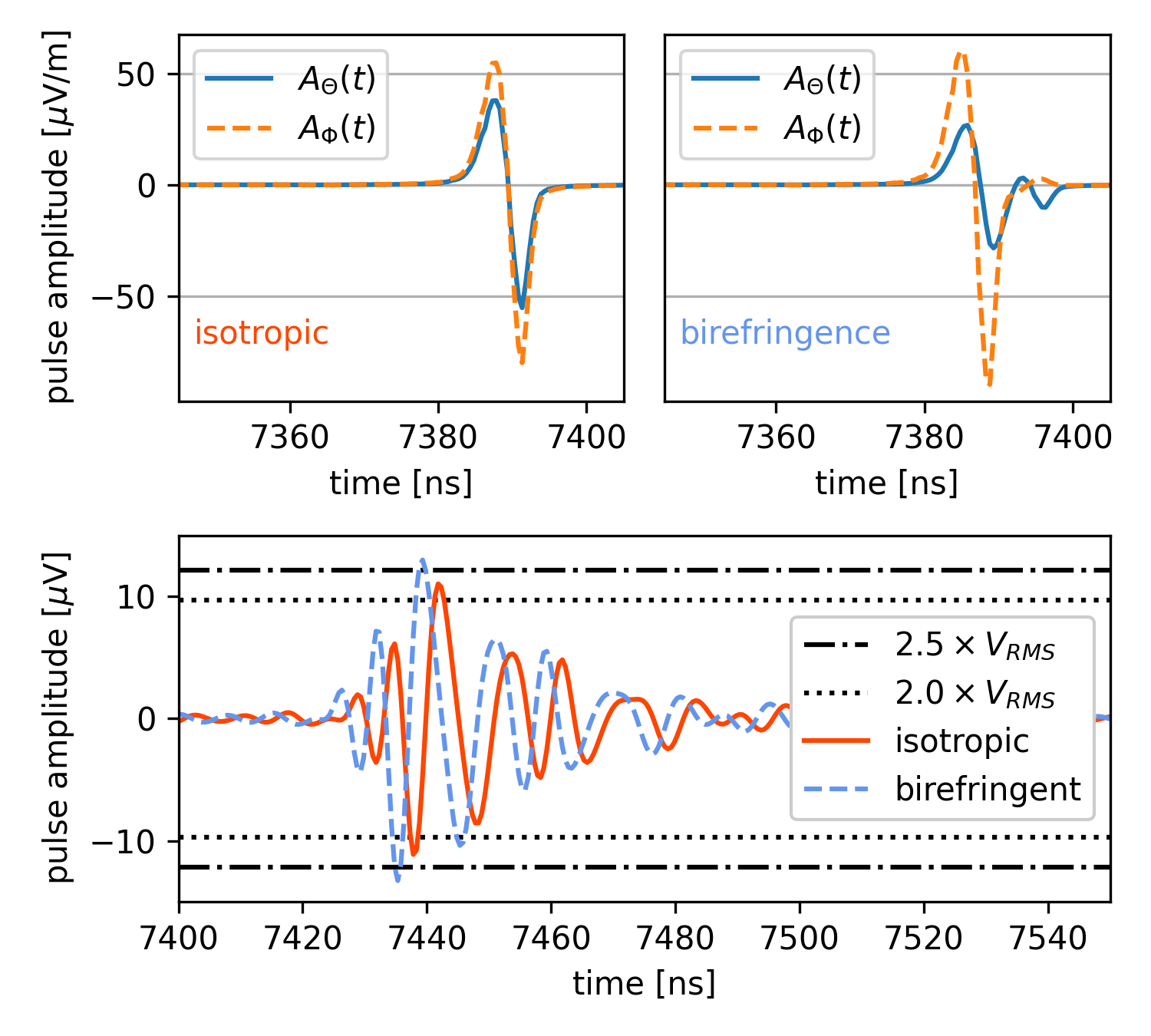}
  \caption{An example of a neutrino event measured by an LPDA antenna. In the birefringent medium, the signal reaches the $2.5 \times V_{rms}$ high-low trigger threshold, while in the isotropic medium it only reaches the $2.0 \times V_{rms}$ high-low trigger threshold. The plots in the top show the electric field arriving at the antenna in the two media (left - isotropic, right - birefringent), while the bottom plot shows the measured voltage after folding in the antenna response. Various trigger thresholds are indicated with dotted/dashed horizontal lines.}
  \label{fig:example_lpda}
\end{figure}

For in-ice radio detectors of neutrinos, these effects can have significant consequences for their sensitivity and reconstruction capabilities. Even though the intensity of the pulse is conserved during propagation (only considering birefringence effects, $1/r^2$ effects and attenuation still reduce the total intensity), the trigger mechanisms used by these detectors are only sensitive to one of the pulse polarizations: The threshold-based trigger \cite{arianna_trigger} developed by the ARIANNA collaboration \cite{ARIANNALimit2020} is sensitive to the horizontal pulse components while the power-based phased array trigger \cite{ara_phasedarray} developed by the ARA collaboration \cite{ARALimit2020} is sensitive to the vertical pulse component. As the pulse shape changes significantly during propagation, it is possible that the trigger mechanisms either miss a signal they otherwise would have detected (Fig.~\ref{fig:example_vpol}) or detect a signal they otherwise would have missed  (Fig.~\ref{fig:example_lpda}). 

In terms of reconstruction, no previous method has taken birefringence effects into account \cite{rnog_energy,rnog_direction,Heyer2026}, making it difficult to predict whether reconstruction is even possible in a birefringent medium. Or, if it is possible, how it would impact the resolution. For reconstructing the shower energy of the neutrino-induced interaction, the most important features in the signal are the intensity (proportional to the shower energy) and the vertex distance over which it was attenuated (inversely proportional to the shower energy). As many of the birefringence-induced changes, like the accumulation of a time delay, are proportional to the vertex distance, there is an opportunity to potentially improve the resolution. For the neutrino direction, an accurate understanding of the relative timing at each antenna, the frequency content in the pulse that constrains the emission angle from the Cherenkov cone, and the pulse polarization are crucial for successful reconstruction. As birefringence can significantly alter the polarization, it introduces an additional source of uncertainty compared to an isotropic medium. For the reconstruction of event topology ($\nu_x$ - NC or $\nu_e$ - CC, see \cite{Heyer2026} for details), the pulse shape is important to find effects from the LPM effect \cite{Landau_1953um,PhysRev.103.1811}, making this aspect also susceptible to uncertainty when introducing birefringence effects.

\section{Birefringence Simulation Strategy}\label{sec:simulations}

To study the effects of birefringence, neutrino signals were simulated using the NuRadioMC \cite{NuRadioMC} and NuRadioReco \cite{NuRadioReco} frameworks, and the integrated birefringence propagation module using the methods described in \cite{Heyer2023}. Since the publication of \cite{Heyer2023}, several aspects of the code have been improved, including the handling of surface reflections and computational efficiency. All improvements are available through the open-source NuRadioMC software. Due to the remaining high computational effort to simulate birefringence effects, several approximations were made to make the simulations feasible. The baseline birefringence model throughout this study is `model A' (Fig. 1 in \cite{Heyer2023}), where the dielectric tensor was interpolated from the data in \cite{voigt} and the three entries were assumed to be parallel at shallow depths. When studying the impact on the results from mismodeling the dielectric tensor, `model B' and `model C' (Fig. 15 in \cite{Heyer2023}) were used. Here, `model B' is very similar to `model A' but with converging dielectric tensor entries at shallow depths, while `model C' is a very simplified approximation with constant permittivity offsets at all depths. As a baseline, we use an ice flow direction of \SI{41}{\degree}, but the impact of mismodeling the direction was studied at systematic offsets of \SI{2}{\degree} and \SI{5}{\degree}.

\subsection{Sensitivity}

The sensitivity of an in-ice radio detector can be estimated via its effective volume $V_{\mathrm{eff}}$. To do this, a volume $V_{\mathrm{full}}$ of sufficient size is simulated around the detector, and neutrino interactions are forced in this volume. Then, NuRadioMC simulates all steps from the neutrino interaction to the trigger decision, including Askaryan emission, signal propagation, and antenna response. We then count the total events simulated, $N_{\mathrm{tot}}$, and the ones passing the trigger threshold of the detector, $N_{\mathrm{trig}}$. Depending on the zenith angle of the neutrino direction, there is a probability that the neutrino is absorbed by the Earth. Therefore, every simulated event is associated with a probability $w$ of reaching the simulated volume. The effective volume is then given by Eq.~\ref{eq:veff}. 

\begin{equation}
\label{eq:veff}
V_{\mathrm{eff}} =
\frac{
    \sum\limits_{i=1}^{N_{\mathrm{trig}}} w_{i,\;\mathrm{trig}}
}{
    \sum\limits_{i=1}^{N_{\mathrm{tot}}} w_{i,\;\mathrm{tot}}
}
\, V_{\mathrm{full}}.
\end{equation}

When comparing the effective volume in a birefringent $V_{\mathrm{eff. \: bire.}}$ medium to an isotropic medium $V_{\mathrm{eff. \: iso.}}$, the total number of simulated events and the simulated volume remain the same while the number of triggered events differs. The two can then be compared by using Eq.~\ref{eq:veff_comp}

\begin{equation}
\label{eq:veff_comp}
\frac{V_{\mathrm{eff. \: bire.}}}{V_{\mathrm{eff. \: iso.}} } \: =
\frac{
    \sum\limits_{i=1}^{N_{\mathrm{bire}}} w_{i,\;\mathrm{bire},\; \mathrm{trig}}
}{
    \sum\limits_{i=1}^{N_{\mathrm{iso}}} w_{i,\mathrm{iso},\; \mathrm{trig}}
}
.
\end{equation}

 We investigate the sensitivity as a function of neutrino energy between \SIrange{0.01}{100}{\exa\eV} in steps of 0.5 in $\log_{10}[E / \SI{}{\eV}]$. The geometry for the triggering antennas was kept minimalistic to reduce the computational effort. For a `shallow' LPDA-based trigger, similar to the one used by the ARIANNA experiment and foreseen for the shallow antennas of the IceCube-Gen2 Radio array, we simulate two LPDA antennas, perpendicular to each other in the azimuth plane at a depth of \SI{3}{\meter} and require that one of the two reaches the trigger threshold. The tines of the two LPDA antennas in this simulation point in the North-South and East-West directions, while the ice flow direction was $41^\circ$. For a `deep' Vpol-based trigger, similar to the one used by the ARA and RNO-G experiments and foreseen for the deep antennas of the IceCube-Gen2 Radio array, we simulate one Vpol antenna at a depth of \SI{150}{\meter} and require that it reaches the trigger threshold. In both cases, the trigger is an amplitude-based high-low trigger on the noiseless voltage trace. To further reduce the computational resources required, a pre-simulation is executed that assumes an isotropic medium with a very small trigger threshold of $0.1 \times V_{rms}$. The events passing the pre-simulation are then re-simulated twice, once in a birefringent and once in an isotropic medium using various trigger thresholds ($2.0$, $2.5$, $3.0$, $3.5$, $4.0$, $4.5$, $5.0$)$\times V_{rms}$. The results from the final simulations are then compared using Eq.~\ref{eq:veff_comp}. Bootstrapping was used to estimate the statistical uncertainties of the calculated ratios.

\subsection{Reconstruction}

\begin{figure*}[tb]
  \centering
  \includegraphics[height=2.3in]{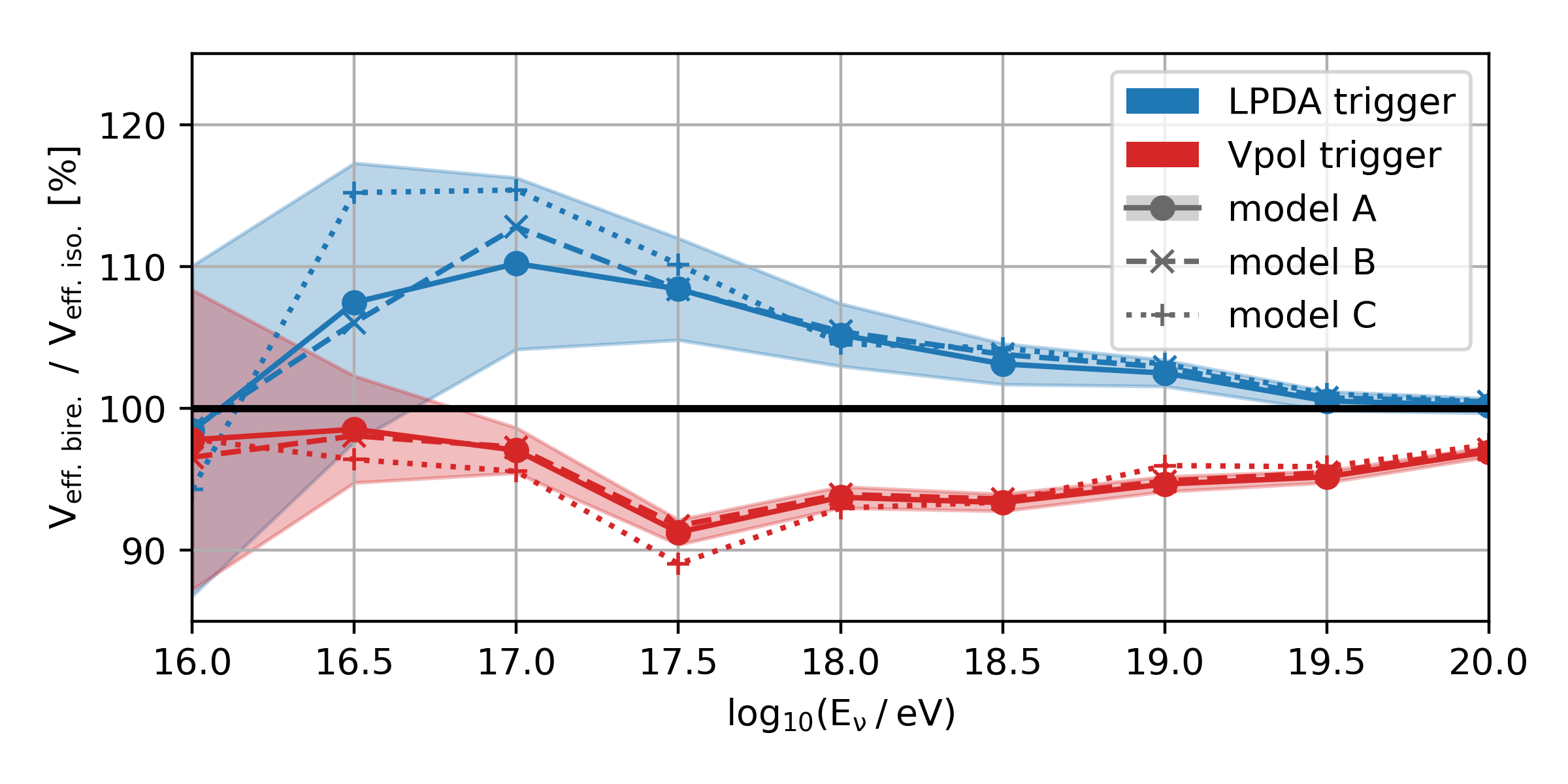}
  \caption{A comparison of the effective volume in a birefringent and isotropic medium. The LPDA-based trigger is shown in blue, and the Vpol-based trigger is shown in red. The solid lines are based on simulations using the birefringence `model A' with the uncertainty regions estimated using bootstrapping shown as shaded regions. The dashed and dotted lines are based on simulations using the birefringence `model B' and `model C' respectively.}
  \label{fig:veff}
\end{figure*}

To investigate the impact of birefringence on the reconstruction capabilities of in-ice radio-based neutrino detectors and to compare the achieved resolution, we repeated the full deep learning reconstruction from \cite{Heyer2026} with a new dataset that included birefringence effects. The previous reconstruction investigated two station components, `shallow' and `deep', based on the current design of the planned IceCube-Gen2 Radio array \cite{Gen2WhitePaper,TDR}. For each station component, 2.1 million events were simulated using a uniform shower energy spectrum and all relevant event topologies ($\nu_x$ - NC and $\nu_e$ - CC ). Then, a large deep learning model was trained for each station component, and, utilizing normalizing flows \cite{norm_flow}, the event-by-event posterior PDF was extracted on the sphere for the neutrino direction and in Euclidean space for the shower energy. In addition, a classifier gave insight into the event topology. For more information about the specifics of the reconstruction, see \cite{Heyer2026}. 

To generate the new dataset, the 4.2 million events from the previous analysis were re-simulated in a birefringent medium using `model A' from \cite{Heyer2023}. As birefringence impacts the sensitivity, not all triggered events from the previous dataset also triggered in the new simulations. To have the same number of events in the new dataset, more events were generated in an isotropic medium with the same simulation settings as before and then re-simulated to fill up the new dataset. In this way, the two datasets have an overlap of about $\sim$85\% of events. Importantly, this strategy introduces a bias in the dataset, as it overrepresents events where both the isotropic and birefringent simulations trigger the detector while neglecting events where the isotropic simulation did not trigger but the birefringent simulation would have. This results in slightly higher average signal-to-noise ratios. However, it was still the best strategy to generate a dataset of sufficient size to train the deep learning model, and it guarantees that the network is trained on the same events, eliminating other potential biases that might arise from different event selections.  While sorting the events into the training, validating, and testing sets, strong attention was paid to the fact that the events in the test dataset of either the isotropic or birefringent simulations do not show up in the training or validating set of the other. This allowed us to cross-test the models on unbiased data from the other simulation. 

After that, the birefringent dataset was treated exactly like the isotropic dataset in the previous analysis. The neural networks for the `shallow' and `deep' station components were trained on the birefringent data with the same hyperparameters as before, and the trained models were evaluated on the respective test datasets, making the results directly comparable. Furthermore, the model that was trained on isotropic data could now be tested on birefringent data, allowing us to quantify the bias that a reconstruction introduces by neglecting birefringence effects. In addition, similar to the checks on systematic uncertainties in the previous analysis, more events were simulated at \(10^{18.0}\,\si{\eV}\) but now re-simulated using `model B' and `model C'. To assess the impact of using the wrong ice flow direction in the birefringence simulations, we generated additional datasets using `model A' with a \SI{2}{\degree} and \SI{5}{\degree} offset in ice flow direction. 

\section{Impact on Neutrino Sensitivity}\label{sec:sensitivity}

The effect of birefringence on the propagation of radio pulses can be seen in Fig.~\ref{fig:veff}. For the LPDA-based trigger, the effective volume gains up to $\sim10\%$ in sensitivity. A closer inspection of the triggered events revealed that this trigger actually gained $\sim20\%$ of new events in the birefringent medium but also lost $\sim10\%$, leaving a net gain of $\sim10\%$. For the Vpol-based trigger, the effective volume loses up to $\sim10\%$ of sensitivity. Here, a closer inspection revealed that this trigger actually gained $\sim5\%$ of new events in the birefringent medium but also lost $\sim15\%$, leaving a net loss of up to $\sim10\%$. 

The change in sensitivity is opposite for `deep' Vpol triggers compared to the `shallow' LPDA triggers. This is because as neutrino interactions occur below the antennas, and due to the properties of Askaryan emission, the radio pulses that reach the antennas are mostly theta-polarized, i.e., they have a strong vertical polarization component (while still being polarized orthogonal to the propagation direction), as opposed to the phi polarization which lies purely in the horizontal plane. Hence, because the vertical polarization component is dominant, birefringence is more likely to transform some of the vertically polarized signal into the horizontal plane, resulting in more signal in the LPDA antennas and less signal in the Vpol antennas. A visualization of these effects is shown in Fig.~\ref{fig:example_vpol} and Fig.~\ref{fig:example_lpda}.

On an absolute scale, the deeper depth at which the Vpol antennas are installed allow for a significantly bigger effective volume per detector station. For the ice at the South Pole (simulated in an isotropic medium), the Vpol-based trigger has an effective Volume of about five times that of an LPDA-based trigger. Compared to this difference, the birefringence induced effects are small but still have a non-negligible impact on the sensitivities of the respective detectors. 

Fig.~\ref{fig:veff} shows the results for a $2.5\times V_{rms}$ high-low noiseless trigger threshold. The other trigger thresholds under investigation showed the same trend within the statistical uncertainties. The ratio shows an energy dependence: it approaches 100\% at very low and very high energies, with the maximum effect observed at moderate energies. This can be explained by how birefringence affects the pulse propagation. Since low-energy neutrinos produce lower-amplitude pulses, they have to occur closer to the detector to be detectable. As birefringence effects accumulate over the full distance between the vertex and the detector, shorter propagation distances mean the pulses are less affected by birefringence, reducing its impact on sensitivity. As energy rises, the propagation distances that can reach the detector increase, as does the impact of birefringence on sensitivity. However, this effect is limited, as the ice sheet is only about \SI{3}{\kilo \meter} thick and horizontal propagation is discouraged by the refractive index profile, which bends signal trajectories downward. Therefore, at higher energies, the propagation distance no longer changes, but the pulse amplitude still increases. In this way, usually both pulses, affected by birefringence or not, will trigger the detector, leaving the ratio at 100\%. As the deeper Vpol-based trigger is sensitive to neutrino interactions from further distances, the approach back to 100\% is shifted to higher energies. Testing the relative sensitivity change for different interpolations of the dielectric tensor data shows that for `model B' it has the same effect as `model A' within the statistical uncertainties. For the more simplified `model C' it shows slightly larger deviations for both antenna types, especially at low energies, but in large, the trend is the same as for the other birefringence models. We conclude that the different interpolations of the dielectric tensor only have a minor effect on the sensitivity. 

\section{Impact on Neutrino Reconstruction}\label{sec:resolution}

\begin{figure*}[tbp]
  \centering
  \includegraphics[height=2.5in]{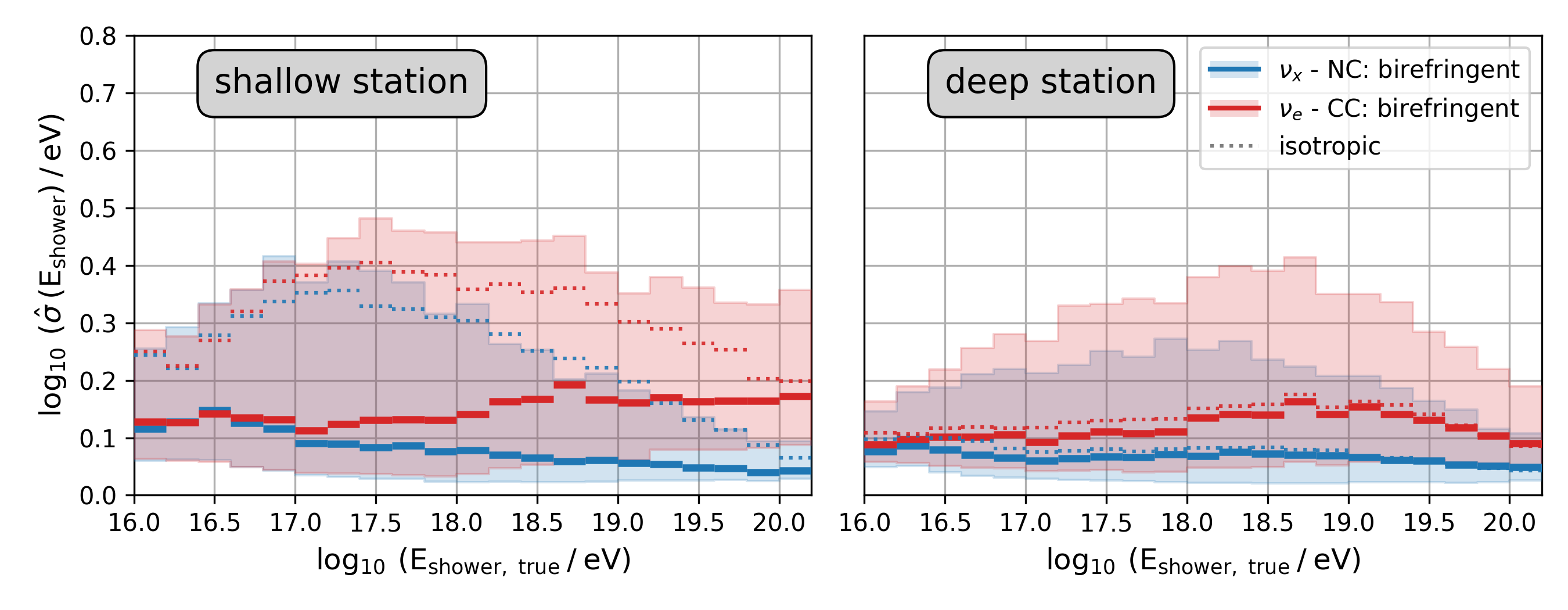}
  \caption{Results for the shower energy reconstruction on the test dataset. The median of the coverage-corrected resolution achieved in an isotropic medium \cite{Heyer2026} is indicated as a dotted line, while the median for the coverage-corrected resolution per energy bin achieved in a birefringent medium is shown as a solid line. The shaded areas indicate the 16th and 84th percentiles of the resolution in a birefringent medium per bin. The results for the '$\nu_x$ - NC' topology are blue while the results for the '$\nu_e$ - CC' topology are red. Left: Results for the 'shallow' station component. Right: Results for the 'deep' station component.}
  \label{fig:energy_resolution}
\end{figure*}

To quantify the impact of birefringence effects on reconstruction capabilities, we directly compare the reconstruction of shower energy, neutrino direction, event topology, and thereby flavor, between the two reconstructions. As in the isotropic medium, we observed that the predicted uncertainty contours were slightly too small for the results of the birefringent dataset (indicated by under-coverage). Consistent with the previous analysis, we perform an energy-dependent coverage correction to account for this, artificially increasing the uncertainty contour size. In this way, the contour sizes are directly comparable between the two reconstructions. For details on the coverage correction, see \cite{Heyer2026}, and to see the coverage comparison between the two reconstructions, see \ref{sec:cov}.

\subsection{Shower Energy Resolution}\label{sec:results_energy}

\begin{figure}[tbp]
  \centering
  \includegraphics[height=1.9in]{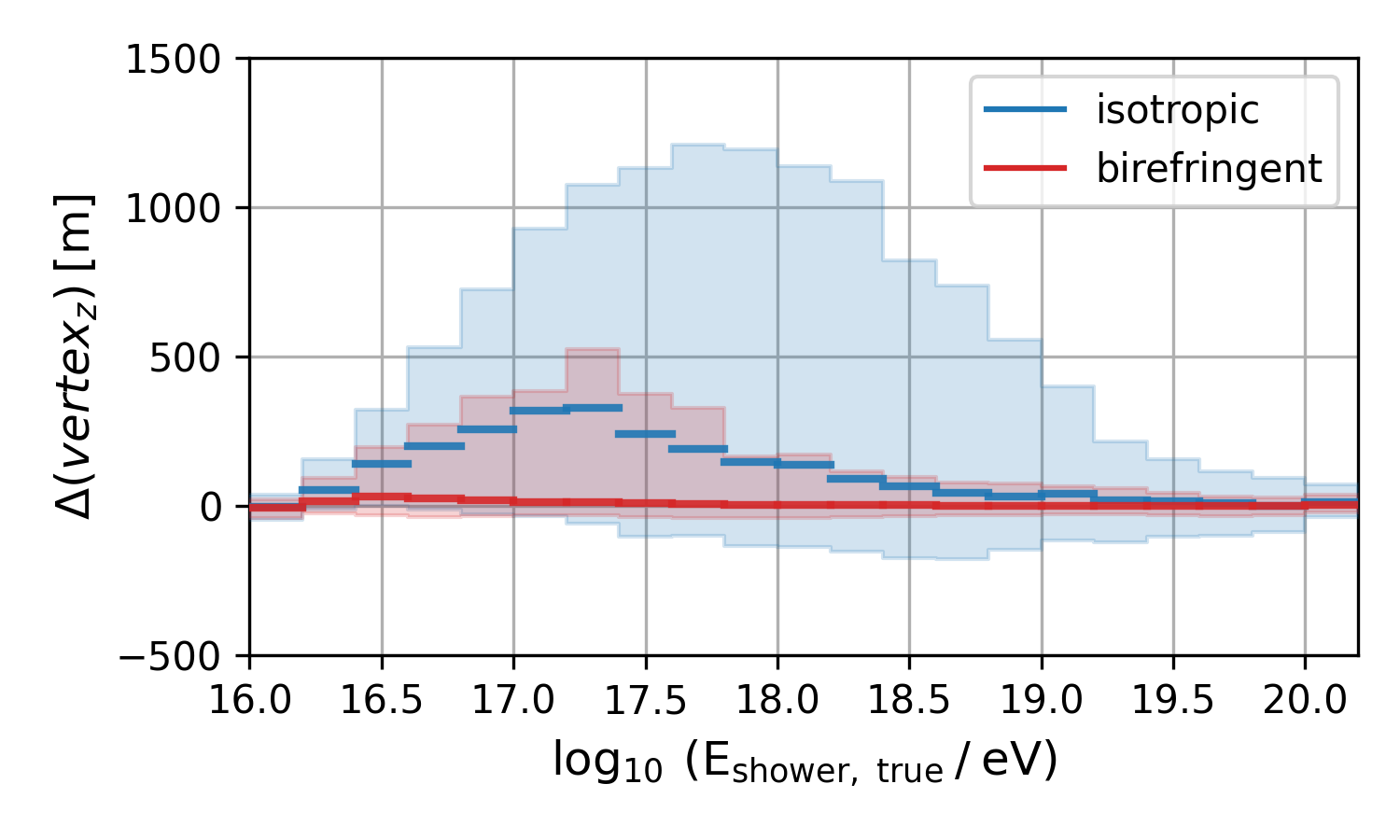}
  \caption{Bias plots for the vertical ($z$) component of the vertex reconstruction, where the y-axis shows the difference between the predicted (taken from the mode of the predicted PDFs) and the MC true vertex location. The lines show the values of the median, while the shaded region shows the 16th and 84th percentiles of the distribution. The results for the reconstruction in an isotropic medium are blue, while the results for reconstruction in a birefringent medium are red.}
  \label{fig:vertex}
\end{figure}

The shower energy resolution on the test datasets can be seen in Fig.~\ref{fig:energy_resolution}. In the same way as for the reconstruction using an isotropic medium, we extract the uncertainty by relying on the 
half-width of the 68\% highest density interval (HDI) of the individually predicted PDF contours.

\begin{figure*}[tbp]
  \centering
  \includegraphics[height=2.5in]{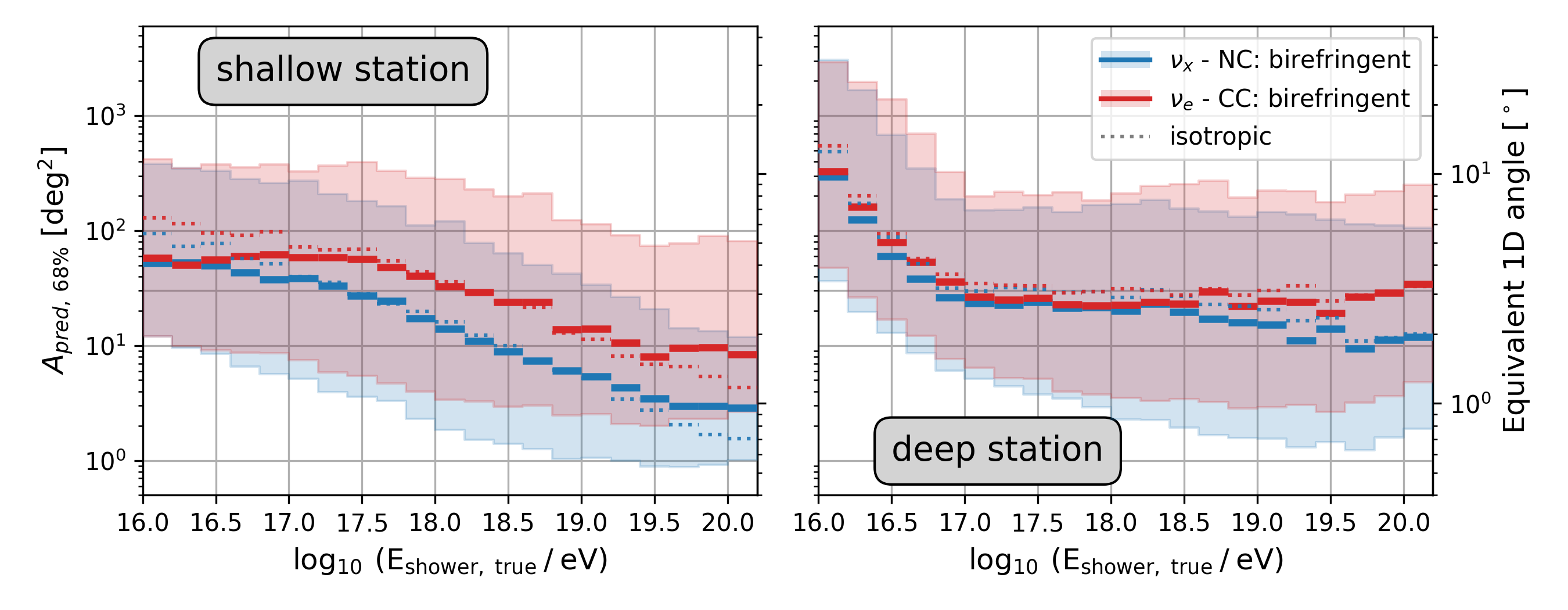}
  \caption{Results for the neutrino direction reconstruction on the test dataset. The median of the coverage-corrected resolution achieved in an isotropic medium \cite{Heyer2026} is indicated as a dotted line, while the median for the coverage-corrected resolution per energy bin achieved in a birefringent medium is shown as a solid line. The shaded areas indicate the 16th and 84th percentiles of the resolution in a birefringent medium per bin. The results for the `$\nu_x$ - NC' topology are blue while the results for the `$\nu_e$ - CC' topology are red. Left: Results for the `shallow' station component. Right: Results for the `deep' station component.}
  \label{fig:direction_resolution}
\end{figure*}

For the `shallow' station component, we observe a significant improvement in the shower energy resolution across the entire energy range. We obtain a median 68\% uncertainty between 0.03 and 0.15 in log(E) for $\nu_x$ - NC events and between 0.1 and 0.2 in log(E) for $\nu_e$ - CC events. For large shower energies, the resolution of the birefringent dataset approaches that of the isotropic dataset, indicating that the improved resolution at higher energy in the isotropic dataset and the improvement from birefringence come from the same source. We interpret this to come from an improved vertex reconstruction. As the antennas are closer together, the `shallow' station component traditionally struggles more with the vertex and thereby shower energy reconstruction compared to the `deep' station component, where the antennas are further apart. While the signal arrival direction can be found from relative time differences in the antennas, the distance to the vertex is more difficult, as the shower energy and the vertex distance modulate the pulse amplitude in a similar way. However, birefringence effects appear to provide an additional handle to determine the vertex position and break the ambiguity between vertex distance and shower energy. This claim had been proposed previously (e.g., \cite{Jordan,Heyer2023}), as birefringence introduces a time delay almost proportional to the vertex distance, and has now been confirmed. In terms of azimuthal dependence of the shower energy resolution, we find improvement across all propagation directions relative to the ice flow. However, the improvement is slightly smaller for directions along the ice flow, which agrees with previous findings of smaller time delays accumulating for these geometries.

To further investigate the claim that the improved shower energy resolution stems from an improved vertex reconstruction, we compare the predicted vertex position to the MC-true vertex position. Especially for the vertical ($z$) component of the vertex position, we find a significant improvement compared to the previous reconstruction in an isotropic medium. Although no bias was observed for the $x$ and $y$ components in either the isotropic or birefringent medium, the band between the 16th and 84th percentiles is smaller in the birefringent medium. For the z-component, however, the previously observed bias disappears almost completely in addition to a smaller band between the 16th and 84th percentiles (Fig.~\ref{fig:vertex}). 

For the `deep' station component, the resolution in the birefringent medium and the isotropic medium is very similar, with a slight improvement especially at lower energies. We obtain a median 68\% uncertainty between 0.03 and 0.1 in log(E) for $\nu_x$ - NC events and between 0.1 and 0.2 in log(E) for $\nu_e$ - CC events. Because vertex reconstruction was already excellent in an isotropic medium, the additional birefringence effects did not have as large an impact as in the `shallow' detector component. While the results from the two reconstructions look very similar, it is important to remember that they are based on a fully re-simulated dataset and a newly trained model; finding the same minimum for both shows how stable the training is and how robust the results are. In terms of azimuthal dependence of shower energy resolution, we find a small improvement for most geometries, but a small deterioration in resolution for geometries right along the ice flow.

\subsection{Neutrino Direction Resolution}\label{sec:results_direction}

The neutrino direction resolution can be seen in Fig.~\ref{fig:direction_resolution}. As in the previous analysis, the resolution is quantified by using the size of the 2D 68\% contour of every event in square degrees. Birefringence effects were expected to complicate the neutrino direction reconstruction \cite{Heyer2023} due to the changed pulse shape and because of the importance of understanding the polarization. However, in our study we see that there is no significant deterioration of resolution when including birefringence effects. This, in turn, implies that an appropriate reconstruction algorithm can learn and untangle all the effects a birefringent medium introduces.

For the `shallow' detector component, we find a similar resolution with slightly better results at low energies and slightly worse results at high energies. The reconstruction estimates a median 68\% uncertainty between 60 and 3 square degrees for $\nu_x$ - NC events and between 70 and 8 square degrees for $\nu_e$ - CC events. In terms of azimuthal dependence on neutrino-direction resolution, we find a small improvement for most geometries, but a small deterioration in resolution for geometries with a small but non-zero angle relative to the ice flow.

\begin{figure*}[tbp]
  \centering
  \includegraphics[height=3in]{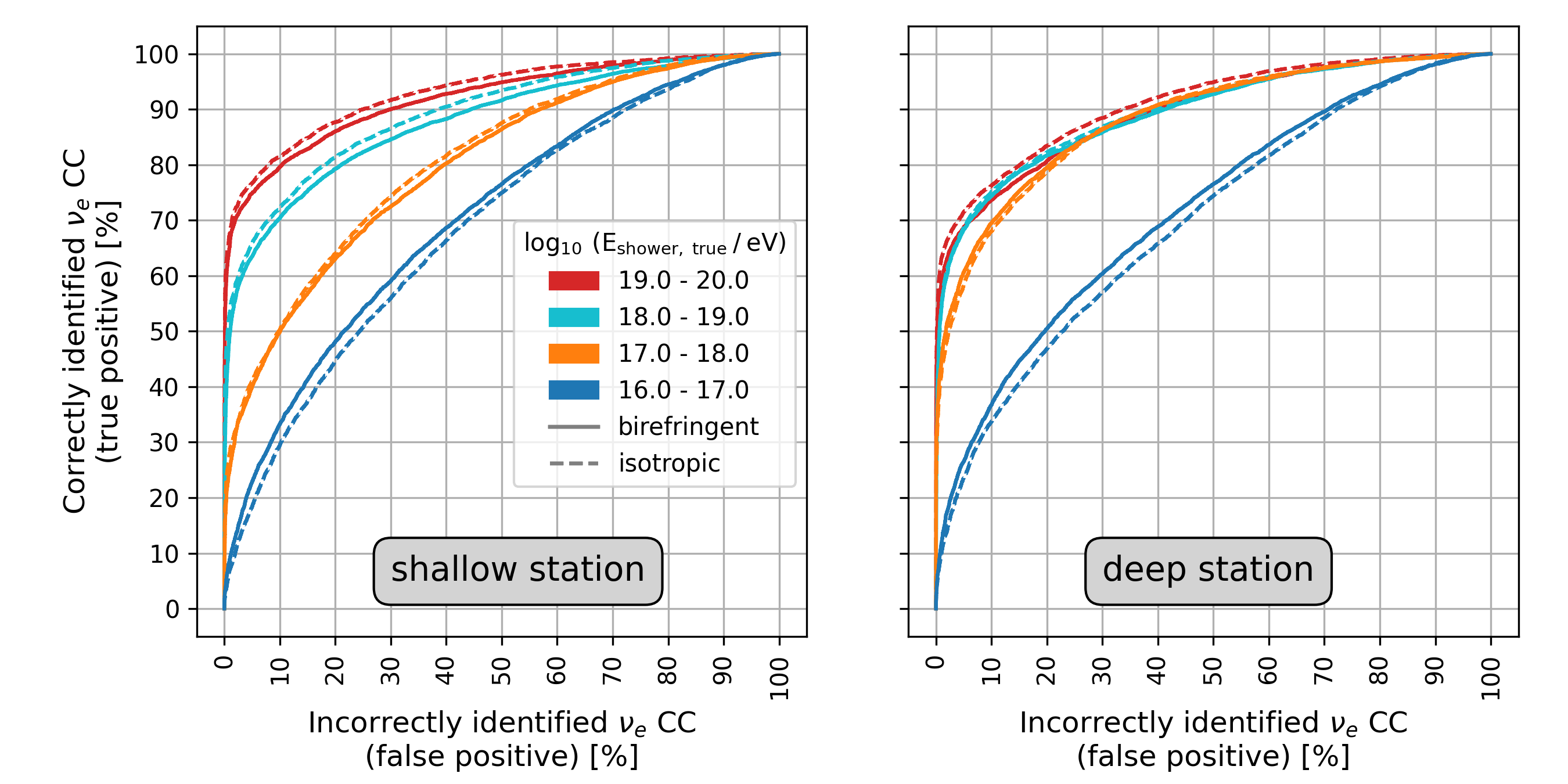}
  \caption{ROC-curve showing the results of the event topology classifier applied to the test dataset. The different colors show the energy bin of the events, and the line style indicates if the simulation used an isotropic \cite{Heyer2026} (dashed) or a birefringent (solid) medium. Left: Results for the 'shallow' station component. Right: Results for the 'deep' station component.}
  \label{fig:flavor}
\end{figure*}

For the `deep' detector component, we find a similar resolution with slightly better results throughout the energy range. The reconstruction estimates a median uncertainty contour size between 300 and 9 square degrees for $\nu_x$ - NC events and between 400 and 20 square degrees for $\nu_e$ - CC events. In terms of azimuthal dependence on neutrino-direction resolution, we find a small improvement for most geometries, but a small deterioration in resolution for geometries aligned with the ice flow.

\subsection{Flavor Resolution}\label{sec:results_flavor}

The results of the event topology reconstruction are shown in Fig.~\ref{fig:flavor}. Here, birefringence effects were also expected to complicate the reconstruction, as they alter the pulse shape the network needs to understand to distinguish $\nu_e$ - CC events from the others. Again, we find that the results are very comparable to those obtained from the reconstruction in an isotropic medium for both station components. In terms of the energy dependence, we find a small improvement for the birefringent reconstruction at low energies and a small deterioration at high energies.

\subsection{Systematic Uncertainties}\label{sec:systematics}

\begin{table*}[t]
\centering
\renewcommand{\arraystretch}{1.8} 

\begin{tabular}{l L{1.4cm} L{1.4cm} L{1.4cm} L{1.4cm} L{1.4cm} L{1.4cm} L{1.4cm} L{1.4cm}}

\toprule
\multirow{3}{*}{} 
& \multicolumn{4}{l}{'shallow' detector component} &\multicolumn{4}{l}{'deep' detector component}\\
\cmidrule(lr){2-5}\cmidrule(lr){6-9}
& \multicolumn{2}{l}{energy} & \multicolumn{2}{l}{direction}
& \multicolumn{2}{l}{energy} & \multicolumn{2}{l}{direction} \\
\cmidrule(lr){2-3}\cmidrule(lr){4-5}\cmidrule(lr){6-7}\cmidrule(lr){8-9}
& $\Delta$log(E) & coverage & $\Psi$[$^{\circ}$] & coverage
& $\Delta$log(E) & coverage & $\Psi$[$^{\circ}$] & coverage  \\
\midrule
baseline & \SI[parse-numbers = false]{-0.01^{+0.08}_{-0.10}}{} & -9\% & \SI[parse-numbers = false]{1.8^{+4.9}_{-1.2}}{} & -14\% & \SI[parse-numbers = false]{-0.01^{+0.09}_{-0.08}}{} & -6\%  & \SI[parse-numbers = false]{4.7^{+17.8}_{-3.7}}{} & -13\% \\
Model B  & \SI[parse-numbers = false]{-0.03^{+0.10}_{-0.10}}{} & -20\% & \SI[parse-numbers = false]{2.1^{+5.1}_{-1.4}}{} & -19\% & \SI[parse-numbers = false]{-0.01^{+0.08}_{-0.08}}{} & -7\%  & \SI[parse-numbers = false]{4.9^{+17.5}_{-3.9}}{} & -13\% \\
Model C  & \SI[parse-numbers = false]{0.12^{+0.14}_{-0.20}}{} & -48\% & \SI[parse-numbers = false]{2.66^{+6.0}_{-1.8}}{} & -31\% & \SI[parse-numbers = false]{0.01^{+0.16}_{-0.10}}{} & -17\%  & \SI[parse-numbers = false]{6.7^{+21.1}_{-5.2}}{} & -20\% \\
2$^{\circ}$ ice flow  & \SI[parse-numbers = false]{-0.01^{+0.08}_{-0.11}}{} & -10\% & \SI[parse-numbers = false]{2.4^{+5.0}_{-1.5}}{} & -27\% & \SI[parse-numbers = false]{-0.01^{+0.08}_{-0.08}}{} & -6\%  & \SI[parse-numbers = false]{4.9^{+17.7}_{-3.9}}{} & -15\% \\
5$^{\circ}$ ice flow & \SI[parse-numbers = false]{-0.01^{+0.09}_{-0.12}}{} & -18\% & \SI[parse-numbers = false]{4.28^{+5.3}_{-2.3}}{} & -46\% & \SI[parse-numbers = false]{0.00^{+0.09}_{-0.08}}{} & -8\%  & \SI[parse-numbers = false]{5.8^{+17.5}_{-4.5}}{} & -19\% \\
\bottomrule
\end{tabular}

\caption{Results from the study of systematic uncertainties for the `shallow' and `deep' detector components for $\nu_x$ - NC events at \SI[parse-numbers=false]{10^{18}}{\eV}. The values for the baseline dataset were taken from figure \ref{fig:bias_vs_energy} for the shower energy bias and the space-angle difference, and from figure \ref{fig:comb_cov} for the maximum under-coverage. Shown is the median value, where the subscript is the 16th percentile and the superscript is the 84th percentile.}
\label{tab:systematics}
\end{table*}

As in the previous analysis, we estimate the statistical uncertainties for shower energy and neutrino direction from the PDFs that the normalizing flow returns. However, estimating the impact of systematic uncertainties is more difficult. Here, we decided to test the trained model on data systematically different from the training data, altering one systematic offset at a time to assess its impact. We expect this to introduce a bias in the reconstructed values, and we use that bias in shower energy and space-angle-difference to quantify the impact of the systematics along with the increased under-coverage of the dataset. However, these are very conservative estimates, as they truly test the models on data significantly different from what they were trained on. Including the knowledge of systematic uncertainties during training would result in a better (and likely smaller) estimation of systematic uncertainties of the resolution, but is beyond the scope of this work.

All results from these tests are compiled in Tab.~\ref{tab:systematics}. The two most appropriate descriptions of the dielectric tensor (baseline/`model A' and `model B') are very similar, but vary slightly at shallow depths (\SI{<200}{\meter}). This is reflected in the small differences apparent in the second row of Tab.~\ref{tab:systematics}. Both station components show only a small deterioration in resolution, most notably the under-coverage of the shower energy reconstruction for the `shallow' detector component drops to $-20\%$. The `model C' on the other hand is a much more simplified description of the dielectric tensor, differing significantly at most depths from `model A'. Also, the performance of the model drops significantly when tested on this dataset, both increasing the bias and worsening the under-coverage. Again, the largest deterioration is observed in the shower energy reconstruction of the shallow `shallow' detector component. We interpret these results as a direct consequence of the conclusions drawn from the shower energy reconstruction: The significant improvement in shower energy resolution was achieved by finding artifacts from the birefringence effects in the data, improving the reconstruction. Therefore, if the birefringence model that these effects are based on is wrongly modeled, a deterioration of resolution can be observed. The other quantities are more robust as their reconstruction does not hinge on these effects. 

For the changes in ice flow direction, we find that the \SI{2}{\degree} difference only has minor effects on the resolution while the \SI{5}{\degree} difference significantly deteriorates the resolution. The largest differences to the baseline data are observed in the direction resolution. Again, this can be interpreted from the induced birefringence effects as the angle to the ice flow determines the amount of interference there is between the two eigenstates, meaning a different angle here results in different pulse shapes with a different polarization, which is crucial for the direction reconstruction.

Further studies were performed to investigate the impact of neglecting birefringence entirely during reconstruction. This is discussed in \ref{sec:cross}, and the results indicate that not including birefringence leads to a large bias to the point where the reconstruction cannot be trusted.

\section{Conclusion and Outlook}\label{sec:conclusion}

In this contribution, we present the first analysis on how the birefringent properties of South Polar ice impact the capabilities of in-ice radio-based neutrino detectors. The findings show that incorporating the knowledge of birefringence effects is crucial when simulating radio propagation in South Polar ice. For the sensitivity to cosmic neutrinos, we find an energy-dependent gain in effective volume of up to 10\% when basing the trigger on a horizontally polarized antenna such as an LPDA. The trigger based on a vertically polarized antenna showed an energy-dependent drop in effective volume of up to 10\%. These findings were robust for several trigger thresholds and parametrizations of the dielectric tensor. In terms of reconstruction of the neutrino energy, direction, and flavor, we find that it is possible to achieve a similar resolution of shower energy, neutrino direction, and event topology in a birefringent medium as in an isotropic medium even though the radio signal is substantially altered by the propagation through a birefringent medium. Furthermore, the results show that these effects can be disentangled by a deep neural network and help to improve the vertex position reconstruction, which, in turn, significantly improves the shower energy resolution. To further investigate the robustness of our findings, we tested the trained reconstruction model on several systematic offsets. The results show that for reasonable deviations in the model parameters (`model B' and \SI{2}{\degree} ice flow offset) the resolution only shows minor deterioration, while for larger offsets (`model C' and \SI{5}{\degree} ice flow offset) there is significant deterioration of the resolution. In general, the reconstructed shower energy was more affected by mismodelling the dielectric tensor, while the neutrino direction was more affected by the ice-flow offset. Our results also show that birefringence effects must be considered when reconstructing neutrino properties. Reconstruction algorithms ignoring the effect of birefringence will lead to wrong results in most cases. 

While these findings specifically use a model of South Polar ice, the general propagation code can be applied to ice at any location as long as the depth-dependent dielectric tensor is known. For the ice near Summit Station in Greenland (the location of the RNO-G experiment), the dielectric tensor is significantly different from that at South Polar ice, as the ice flow is only about \SI{\sim1.5}{\meter\per\year} \cite{iceflow_summit}. Therefore, birefringence will manifest differently for radio pulses traversing the ice near Summit Station compared to the ice near South Pole. Dedicated studies are required to investigate how. Furthermore, to improve our understanding of the impact birefringence has on in-ice radio-based neutrino detectors, we advocate for dedicated measurements of birefringence effects in South Polar ice where the ice flow is strongest. 

\section*{Acknowledgments}
This work is supported by the European Union (ERC, NuRadioOpt, 101116890) and by the Swedish Research Council (VR) via the project 2021-05449. This work used resources provided by the National Academic Infrastructure for Supercomputing in Sweden (NAISS), partially funded by the Swedish Research Council through grant agreement no. 2022-06 725.

\bibliographystyle{JHEP}
\bibliography{ref}

\appendix

\section{Coverage}\label{sec:cov}

\begin{figure}[tbp]
  \centering
  \includegraphics[height=3.8in]{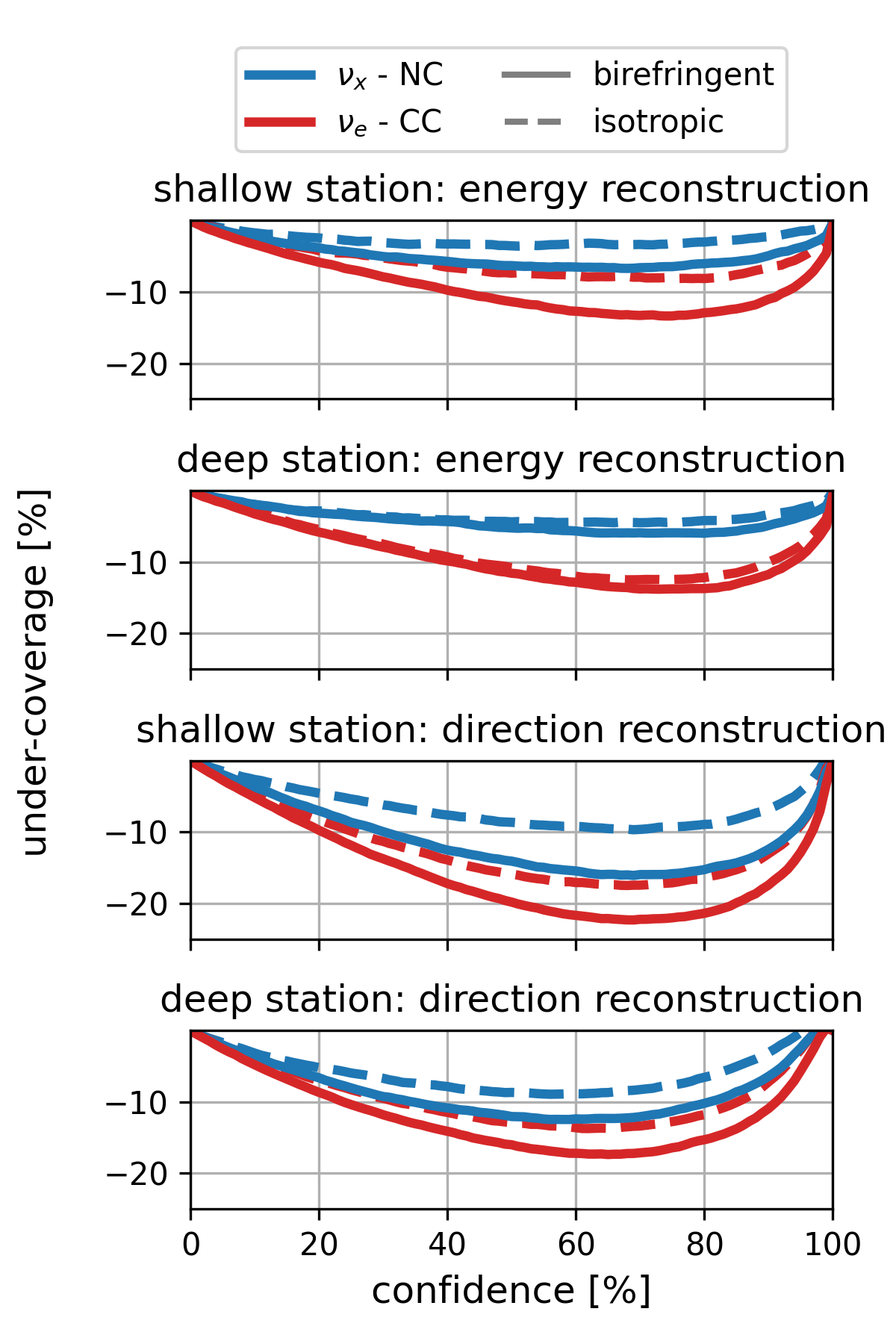}
  \caption{Coverage for the energy and direction reconstruction for the `shallow' and `deep' components. The data was split by event topology with $\nu_x$ - NC in blue and $\nu_e$ - CC in red. The dashed lines indicate the results from the isotropic reconstruction \cite{Heyer2026}, and the solid line indicates the new results from the birefringent reconstruction.}
  \label{fig:comb_cov}
\end{figure}

Fig.~\ref{fig:comb_cov} shows the under-coverage of the models trained on isotropic/birefringent data for the `shallow'/`deep' detector component. For all of them, there is a systematic worsening of under-coverage for the models trained on birefringent data by up to $\sim5\%$. However, the trend from the previous analysis stays consistent, where the $\nu_e$ - CC experience more under-coverage than the $\nu_x$ - NC events. From these results, we draw the conclusion that the seemingly more complex structure of some events ($\nu_e$ - CC and events simulated with birefringence) is underestimated by the models, resulting in an overconfidence with uncertainty contours that are too small. Potential improvements to reduce the over-confidence of the models in future analysis can include more training data, either through further simulations or data augmentation of the existing simulations.

\section{Cross Checks}\label{sec:cross}

\begin{figure*}[!t]
  \centering
  \includegraphics[height=4in]{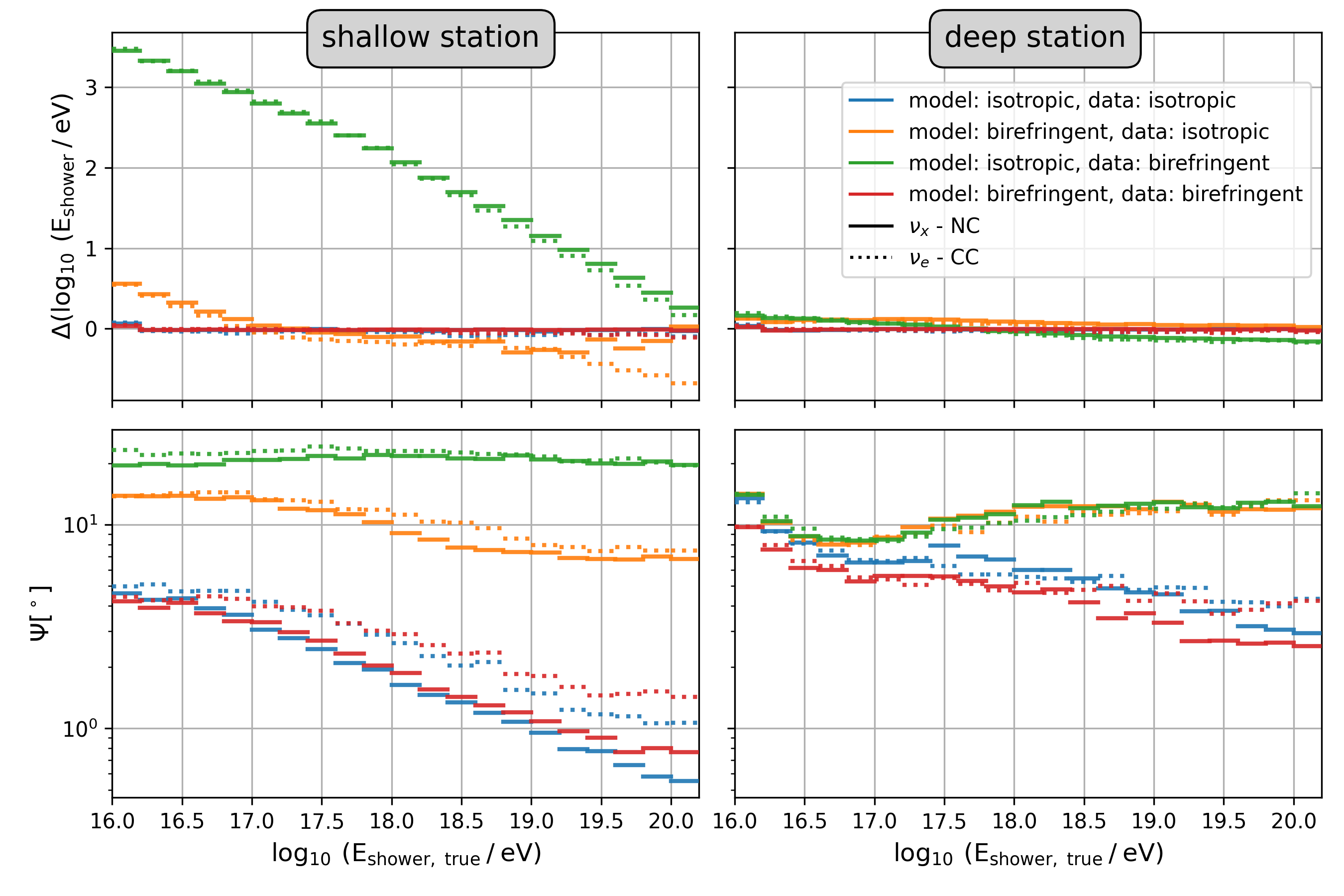}
  \caption{Resolution in terms of energy bias and space-angle-difference. The lines show the median of the distribution. The colors show different combinations of datasets in training and testing. Blue: The model was trained and tested on data simulated in the same isotropic ice medium (same as in \cite{Heyer2026}). Orange: The model was trained on data simulated in a birefringent ice medium and tested on data simulated in an isotropic ice medium. Green: The model was trained on data simulated in an isotropic ice medium and tested on data simulated in a birefringent ice medium. Red: The model was trained and tested on data simulated in the same birefringent ice medium (same as in \ref{sec:resolution}). Top: Bias plots for the shower energy prediction, where the y-axis shows the difference between the predicted (taken from the mode of the predicted PDFs) and the MC true shower energy. Bottom: Space-angle difference between the predicted (taken from the mode of the predicted PDFs) and the MC true direction vector.}
  \label{fig:bias_vs_energy}
\end{figure*}

The presented results in Sec.~\ref{sec:resolution} show the resolution when the model is trained and tested on birefringent data, while \cite{Heyer2026} shows the resolution when the model is trained and tested on isotropic data (both with some considerations regarding certain systematic uncertainties). In this section we explore the implications if the models are trained on isotropic/birefringent data but then tested on birefringent/isotropic data. The results then give a sense of the danger in neglecting birefringence in a reconstruction study or a assuming a birefringent medium while the ice is isotropic.

The results in Fig.~\ref{fig:bias_vs_energy} are presented as the median bias on the shower energy and space-angle-difference as a function of shower energy. The blue lines indicate the results from \cite{Heyer2026} while the red lines indicate the results from this work in Sec.~\ref{sec:resolution}. The more interesting information lies in the green and orange lines, where the trained models are tested on the other dataset. Several conclusions can be drawn from this comparison. First, the `shallow' detector components are more vulnerable to a mismatch in the datasets, while the `deep' detector component is more robust to these changes. Second, for most cases (other than the direction reconstruction of the `deep' detector component where there is no difference apparent) it is better to assume a birefringent medium and be wrong than to assume an isotropic medium and be wrong. Especially in the shower energy reconstruction, the model trained on isotropic data is unable to extract any useful information from the birefringent data. This effect is well understood, as the dataset simulated with birefringence includes events from geometries where birefringence only had a minor effect on the propagation, resulting in a pulse shape very similar to the pulse simulated in an isotropic medium. Therefore, a model trained on this data, which is then evaluated on data simulated in an isotropic medium, can still extract useful information from it, while this is not true for the opposite case.  

\end{document}